\pdfoutput=1
\PassOptionsToPackage{table}{xcolor}
\documentclass[sigconf, nonacm]{acmart}

\renewcommand\footnotetextcopyrightpermission[1]{}

\usepackage{booktabs}
\usepackage{tabularx}
\usepackage{graphicx}
\usepackage{xcolor}
\usepackage{placeins}
\usepackage{stfloats}

\graphicspath{{figs/}}

\definecolor{FrozenHeader}{HTML}{EBF0F5}
\definecolor{FrozenSection}{HTML}{F0EEF4}
\definecolor{FrozenRow}{HTML}{EDF6F5}
\definecolor{FrozenBest}{HTML}{CCE3E0}

\newcommand{\frozenbest}[1]{%
  \cellcolor{FrozenBest}\textbf{#1}%
}

\begin{document}

\title{Say What You Want, Skip What You Don't: Steering Generative Recommenders via Decoupled Reading and Descendant Look-Ahead}

\author{Kairan Zhang}
\authornote{Both authors contributed equally to this research.}
\email{kzhang537-c@my.cityu.edu.hk}
\affiliation{%
  \institution{City University of Hong Kong}
  \city{Hong Kong}
  \country{China}
}

\author{Haoran Wang}
\authornotemark[1]
\email{hwang965-c@my.cityu.edu.hk}
\affiliation{%
  \institution{City University of Hong Kong}
  \city{Hong Kong}
  \country{China}
}

\author{Xiongfeng Shan}
\affiliation{%
  \institution{Shenzhen Technology University}
  \city{Shenzhen}
  \country{China}
}

\author{Hanchong Chen}
\affiliation{%
  \institution{The Hong Kong Polytechnic University}
  \city{Hong Kong}
  \country{China}
}

\author{Xing Tang}
\email{xing.tang@hotmail.com}
\affiliation{%
  \institution{Shenzhen Technology University}
  \city{Shenzhen}
  \country{China}
}

\author{Xiuqiang He}
\authornote{Corresponding author.}
\email{he.xiuqiang@gmail.com}
\affiliation{%
  \institution{Shenzhen Technology University}
  \city{Shenzhen}
  \country{China}
}

\begin{abstract}
Generative recommenders decode items as semantic IDs (SIDs) from interaction history, yet users often express immediate preferences in natural language, including negations and mixed requests like ``something lighthearted, no politics.'' Fine-tuning the recommender on such requests causes request misreading: in diagnostic probes, polarity accuracy on held-out negation idioms falls from 67.6\% to 40.0\%, and single-polarity controllers cannot express mixed constraints. We propose ReqSteer, which keeps the recommender frozen and delegates parsing to a Compositional Request Reader scoring attributes and constraint count via textual entailment. Because SIDs form a finite catalog trie, Cumulative Descendant Look-Ahead aggregates over real descendant items so compliant candidates survive early beam pruning, while Co-Visitation History Support addresses user-agnostic tie-breaking. Under cross-annotation and dual-threshold evaluation on MIND, Beauty, and ML-25M, ReqSteer attains the highest positive satisfaction among frozen-backbone controllers in all three domains, outperforms a backbone-retrained controller sharing the same Reader on every ML-25M request metric and every Beauty ranking metric, improves joint satisfaction across all six MIND dual-condition groups, and transfers across five backbones and two domains without retraining.
\end{abstract}

\keywords{Generative Recommendation, Natural Language Control,
Decoding-Time Guidance, Controllable Recommendation}

\maketitle
\pagestyle{plain}
\raggedbottom

\section{Introduction}
\label{sec:introduction}

\begin{figure*}[t]
    \centering
    \includegraphics[width=\textwidth]{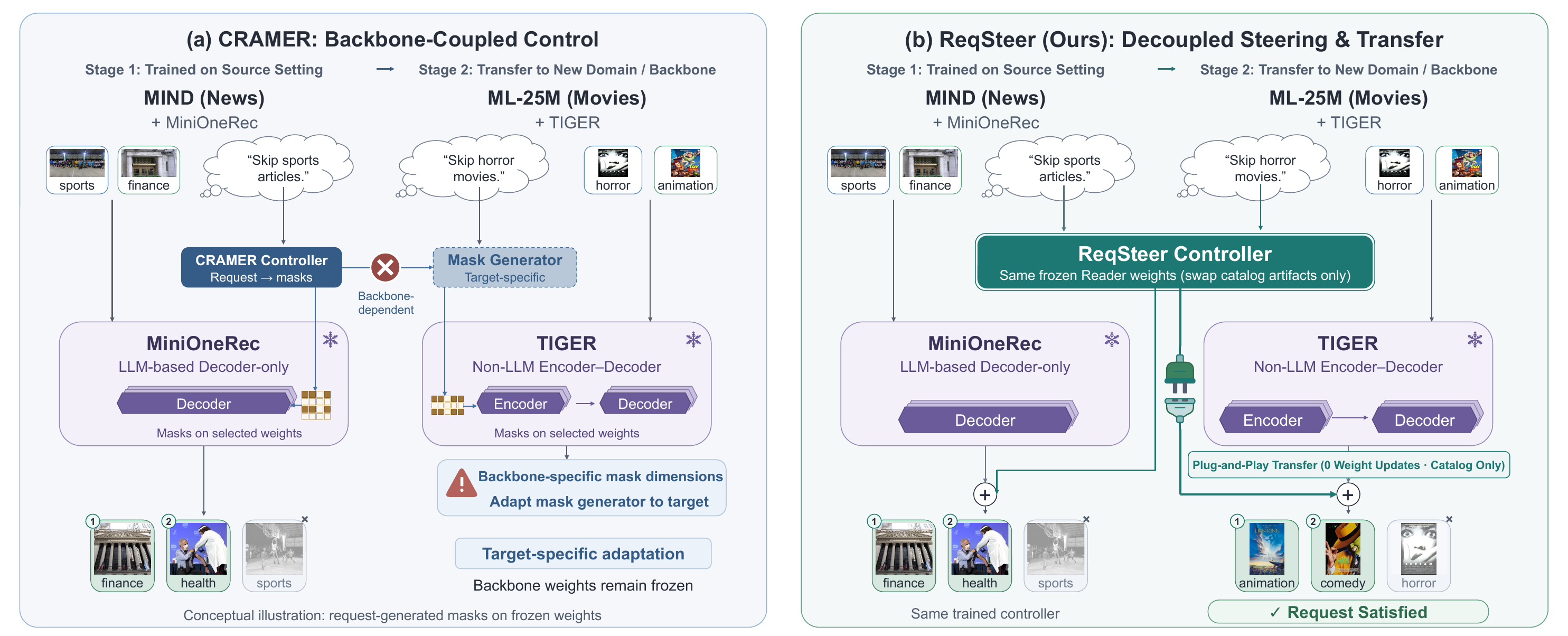}
    \caption{\textbf{Backbone-coupled control vs.\ decoupled transfer.} (a)~\textit{CRAMER} keeps backbone weights frozen but generates host-specific feed-forward masks, requiring target adaptation for each new architecture or domain. (b)~\textit{ReqSteer} decouples request reading from decoding-time score addition, transferring across architectures and domains by swapping only parameter-free catalog artifacts with zero weight updates. Section~\ref{sec:exp-transfer} evaluates cross-backbone transfer on MIND (including TIGER) and cross-domain transfer to Beauty and ML-25M separately.}
    \label{fig:motivation}
\end{figure*}

A user browsing recommendations may state an immediate preference in one phrase, such as ``spare me the celebrity gossip'' or ``something lighthearted, skip politics,'' that overrides long-term click history \citep{Jannach2021CRS,Gao2021CRS}. Generative recommenders replace retrieve-then-rank pipelines with autoregressive decoding over discrete semantic IDs (SIDs) \citep{TIGER,LC-Rec,OneRec,MiniOneRec,ETEGRec,OpenP5}. Interaction history records past consumption rather than dislikes, and critiquing interfaces restrict feedback to predefined attributes of displayed items \citep{ChenPu2012,Wu2019Critiquing}. Unlike open-ended controlled text generation \citep{FUDGE,GeDi,NeuroLogic}, where future compliance over unbounded continuations must be estimated with discriminators or rollouts, every legal SID prefix maps to a finite catalog subset, so compliance can be computed directly over real descendants during search.

Turning this property into a controller faces three bottlenecks and a portability barrier. Fine-tuning the backbone on request-conditioned sequences, as in prompt- and joint-head tuning \citep{RecLM-gen,InstructRec,DPR}, erodes pretrained negation representations: in our diagnostic tuning probes (prompt fine-tuning and attribute-embedding control), linear polarity accuracy on held-out negation idioms falls from 67.6\% to 40.0\% (Section~\ref{sec:exp-reading}). Meanwhile, single-polarity or global-softmax controllers cannot represent mixed constraints (``want $X$, avoid $Y$'') or non-exclusive cross-facet preferences. Together, these failures constitute \textit{Request Misreading}.

Decoupling reading from backbone updates avoids representation erosion, yet late control still fails. Post-hoc reranking \citep{CTRL-Rec} scores only completed items, and joint embedding retrieval \citep{JAM} bypasses prefix decoding. Isolating decoding timing under the same frozen host and trained Reader shows that leaf-only scoring (\texttt{Leaf-Only}) drops the all-satisfied list rate (AllSat) on Amazon Beauty from 69.0\% to 33.8\% (Section~\ref{sec:exp-ablation}), because finite-beam search discards compliant subtrees before full identifiers form (\textit{Early Beam Pruning}).

Prefix look-ahead alone introduces a third issue: a descendant potential rewards each prefix for the density of compliant items beneath it regardless of user identity, and under strong control this term outweighs host log-probability gaps between compliant subtrees (\textit{User-Agnostic Tie-Breaking}). Internal neuron gating \citep{CRAMER} keeps the backbone frozen but binds control masks to host-specific hidden dimensions, so every new architecture requires per-host retraining (Figure~\ref{fig:motivation}(a)); even with retraining, its positive satisfaction (Sat) spans 30.0\% to 73.5\% across five target hosts on MIND (Section~\ref{sec:exp-transfer}).

We introduce \textbf{ReqSteer}, a decoding-time controller for closed schemas of a few dozen catalog attributes across multiple facets, supporting up to two signed preferences per request. Its \textit{Compositional Request Reader} counters request misreading by scoring per-attribute mention, polarity (unmentioned, want, avoid), and preference count as textual entailment hypotheses \citep{Yin2019ZeroShot} trained solely on request text; its within-facet centered weights express both single-condition and mixed-polarity queries without cross-facet mutual exclusivity. During beam search, \textit{Cumulative Descendant Look-Ahead} aggregates those weights into parameter-free smooth-max potentials over real catalog descendants at every internal depth to mitigate early beam pruning without hard masks or learned step-wise planners. To address user-agnostic tie-breaking, \textit{Co-Visitation History Support} reinjects train-only collaborative evidence into positive-led look-ahead and post-beam reranking. Interfacing solely through next-token log-probabilities and trie edges yields \textit{Portability without Retraining} across hosts and domains by swapping only catalog descriptions, SID tries, and training co-visitations (Figure~\ref{fig:motivation}(b)), while leaving unconditioned predictions unchanged by construction.

We evaluate ReqSteer on MIND, Amazon Beauty, and MovieLens-25M (ML-25M) across six generative architectures and three scales (0.5B--3B). Our contributions are:
\begin{itemize}
    \item An empirical diagnosis showing how diagnostic request-conditioned backbone tuning erodes unseen negation comprehension and how terminal scoring loses compliant items to early beam pruning.
    \item ReqSteer, a modular controller pairing a decoupled Compositional Request Reader for 0/1/2-condition entailment parsing with parameter-free Cumulative Descendant Look-Ahead and Co-Visitation History Support; its log-probability interface provides Portability without Retraining and exact no-request preservation.
    \item Cross-annotation and dual-threshold results showing that ReqSteer achieves the highest positive satisfaction among frozen-backbone controllers in all three domains (and lowest violation on Beauty and ML-25M), surpasses a backbone-retrained controller sharing the same Reader on every ML-25M request metric and every Beauty ranking metric, improves joint satisfaction across all six MIND dual-positive (PP) and mixed-polarity (PN) settings, and transfers without retraining across five target backbones and two domains.
\end{itemize}

\section{Related Work}
\label{sec:related-work}

\subsection{Controllable and Constrained Autoregressive Decoding}
\label{sec:rw-decoding}

Decoding-time steering of frozen generators originated in open-ended controlled text generation, where inference-time methods reweight next-token distributions via latent gradient updates, class-conditional discriminators, learned future classifiers, or rollout look-ahead heuristics \citep{PPLM,GeDi,FUDGE,NeuroLogic}. Because open-ended text continuations span an unbounded sequence space, these methods must approximate whether a partial prefix will satisfy constraints at completion.

In autoregressive entity retrieval and generative recommendation, output sequences lie on a finite prefix trie of catalog identifiers \citep{GENRE,DSI}. Recent decoding-time methods intervene inside SID beam search in three ways. Rule-based hard prefix masks prune invalid branches on static category or catalog constraints \citep{STATIC,GRACE,CatGuidedGR}, enforcing rigid binary cuts that cannot balance soft multi-condition scores. Prefix-level score adjustment methods add step-wise signals tailored to fixed recommendation objectives: reducing amplification bias and homogeneity \citep{D3}, enforcing multi-objective group quotas via primal-dual updates \citep{SPDD}, or restoring collaborative signals through personalized natural language \citep{Han2026}. Learned step-wise planning and reward-guided decoders train auxiliary planning heads or step-wise reward models to steer prefix expansion \citep{PAG,RGD}, adding dedicated guidance parameters trained for a target retrieval setup. ReqSteer differs from all three clusters: unlike hard masks, it applies soft multi-depth potentials; unlike fixed-objective prefix adjustments, it reads ad-hoc user requests (including mixed-polarity pairs) into signed, facet-centered attribute weights; and unlike learned step-wise planners, its look-ahead aggregates directly over actual catalog descendants with zero trainable parameters.

\subsection{Generative Retrieval and Semantic-ID Recommendation}
\label{sec:rw-genrec}

Generative recommenders formulate item prediction as autoregressive generation of discrete SIDs learned through residual quantization \citep{RQ-VAE} or end-to-end tokenization. Existing architectures span encoder--decoder transformers \citep{TIGER,OpenP5}, jointly trained item tokenizers \citep{ETEGRec}, and decoder-only language model backbones scaled to industrial catalogs \citep{LC-Rec,OneRec,MiniOneRec,OpenOneRec}. Across these architectures, hierarchical decoding shares a search bottleneck: finite-beam traversal over SID prefixes can discard relevant items before terminal tokens are reached \citep{UnderstandingSID}. ReqSteer treats the recommender strictly as a token scorer over legal trie transitions, so the same controller runs across fixed-length, unconstrained, and variable-length SID hosts regardless of tokenizer or backbone design.

\subsection{Natural-Language Steering of Recommenders and Representation Erosion}
\label{sec:rw-steering}

User-controllable recommendation began with structured attribute critiquing over displayed items \citep{ChenPu2012,Wu2019Critiquing,Luo2020LLC} and multi-turn conversational systems \citep{Jannach2021CRS,Gao2021CRS}, which rely on explicit interaction loops rather than single-turn steering of a generative sequence decoder. Neural approaches to single-turn steering fall into three regimes. Backbone fine-tuning methods update recommender parameters to follow prompts, instructions, or polarity-routed objectives through supervised tuning, reinforcement learning, or multi-head optimization \citep{P5,TALLRec,InstructRec,RecLM-gen,DPR,MHP}. Our experiments (Section~\ref{sec:experiments}) show that diagnostic request-conditioned backbone tuning erodes unseen negation comprehension and that backbone-updated controllers shift unconditioned recommendation accuracy, consistent with prior NLP findings on negation brittleness \citep{KassnerSchuetze2020,Hosseini2021,ThunderNUBench}, probing classifiers \citep{Belinkov2022}, and fine-tuning feature distortion or catastrophic forgetting \citep{Kumar2022,Luo2023Forgetting}. Internal gating methods keep backbone weights frozen and train auxiliary encoders to modulate host feed-forward activations \citep{CRAMER}, but those gates remain bound to a single host's hidden geometry. Post-hoc and embedding-space methods avoid host internals by interpolating external request scores after item generation \citep{CTRL-Rec} or retrieving candidates in a joint user--request space \citep{JAM}, which leaves prefix beam search unguided. ReqSteer instead isolates request reading inside a textual entailment model \citep{Yin2019ZeroShot} trained free of interaction gradients, and executes prefix-level control without host-specific parameters.

\section{Methodology}
\label{sec:methodology}

\subsection{Controlling a Frozen Generative Recommender}
\label{sec:method-setup}

Let $H=(H_0,\dots,H_{m_H-1})$ be a user's visible history and $x$ an optional natural-language request. A frozen recommender $P_\theta$ decodes item $i\in\mathcal{I}$ as a semantic ID (SID) sequence $z(i)=(z_1,\dots,z_L)$ via width-$B$ beam search with unconditioned log-score $S_\theta(i\mid H)$ (including host suffix tokens). The host receives only $H$ and the prefix, never $x$. Each item carries build-time binary attributes $a_i\in\{0,1\}^K$ across $K$ values partitioned into facets $\mathcal{F}(v)$.

\begin{figure*}[t]
  \centering
  \includegraphics[width=\textwidth]{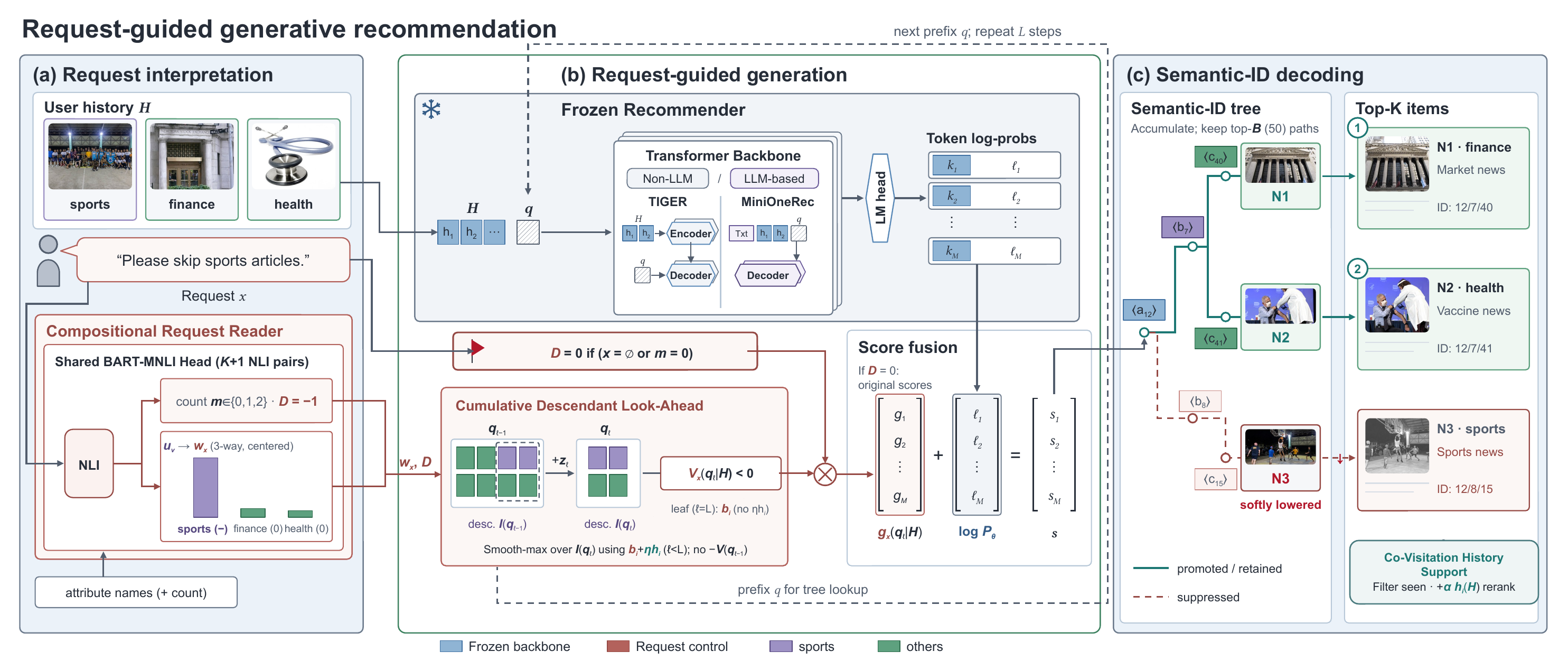}
  \caption{\textbf{Overview of ReqSteer.} (a)~\textit{Request interpretation}: the \textit{Compositional Request Reader} scores $K+1$ natural language inference pairs to output count $m\in\{0,1,2\}$, dominant polarity $D$, and facet-centered weights $w_x$. (b)~\textit{Request-guided generation}: a frozen recommender consumes only $H$, while \textit{Cumulative Descendant Look-Ahead} adds descendant potentials $V_x(q_\ell\mid H)$ ($\ell<L$) and leaf affinity $b_i$ ($\ell=L$) to token log-probabilities (bypassed when $D=0$). (c)~\textit{Semantic-ID decoding}: beam search accumulates step bonuses over $L$ steps, and \textit{Co-Visitation History Support} filters seen items and applies $+\alpha h_i(H)$ reranking.}
  \label{fig:method}
\end{figure*}

ReqSteer separates a trainable Compositional Request Reader from a parameter-free Executor combining Cumulative Descendant Look-Ahead, Co-Visitation History Support, and a Host Decoding Adapter (Figure~\ref{fig:method}). With prefix $q_\ell=(z_1,\dots,z_\ell)$, the controlled score for a unique fixed-length SID is
\begin{equation}
\begin{aligned}
S_x(i\mid H)
&= S_\theta(i\mid H)
  + \sum_{\ell=1}^{L-1} V_x(q_\ell\mid H) \\
&\quad + b_i + \alpha h_i(H),
\qquad b_i=a_i^\top w_x,
\end{aligned}
\label{eq:objective}
\end{equation}
where $w_x\in\mathbb{R}^K$ holds attribute weights, $V_x(q_\ell\mid H)$ is the internal look-ahead potential, and $h_i(H)$ is training co-visitation support scaled by $\alpha$. When $x$ is empty or specifies no preference, an exact bypass sets $w_x=\mathbf{0}$ and $\alpha=0$, returning $S_\theta(i\mid H)$ unchanged (collisions and variable-length hosts appear in Appendix~\ref{app:adapters}).

\subsection{Compositional Request Reader}
\label{sec:method-reader}

A single global polarity with a $K$-way softmax cannot express mixed-polarity requests (``want comedy, avoid romance'') or cross-facet conjunctions. Building on entailment-based zero-shot natural language inference (NLI) classification \citep{Yin2019ZeroShot}, the Compositional Request Reader initializes BART-large-MNLI \citep{BART,MNLI} with a four-output linear head. For nonempty $x$, it scores $K$ pairs (\emph{``This text is about \{value name\}.''}) plus one cardinality pair (\emph{``This text is about the number of distinct preferences in the request.''}). Each attribute pair predicts three class logits (unmentioned, wanted, excluded), yielding mention log-odds $u_v$ and signed polarity; the cardinality pair predicts preference count $m\in\{0,1,2\}$ (exact logit formulas in Appendix~\ref{app:reader-training}).

The top-$m$ attributes by $u_v$ receive active signs $s_v\in\{-1,+1\}$ (zero otherwise). If $x$ is empty or $m=0$, dominant polarity is $D=0$ and control is bypassed; otherwise, the highest-$u_v$ active attribute $v^*$ sets $D=s_{v^*}$, routing direction-specific scales $(\lambda,\eta,\alpha)$. From uncentered signal $r\in\mathbb{R}^K$ and scalar $d$, the Reader centers weights within each facet $\mathcal{F}(v)$:
\begin{equation}
w_{x,v}
= \lambda d\left(r_v
  - \frac{1}{|\mathcal{F}(v)|}\sum_{j\in\mathcal{F}(v)} r_j\right).
\label{eq:reader-weights}
\end{equation}
For $m=1$, $r=\operatorname{softmax}(u)$ and continuous polarity confidence $d\in[-1,1]$ preserve soft uncertainty; for $m=2$, $r=s/2$ and $d=1$ let dual-positive and mixed-polarity constraints act jointly while keeping every facet zero-sum. The Reader trains solely on domain-local request bundles without interaction gradients (Appendix~\ref{app:reader-training}). Because attributes enter as text hypotheses, a trained Reader applies to new vocabularies without architectural changes.

\subsection{Cumulative Descendant Look-Ahead}
\label{sec:method-lookahead}

Terminal scoring (\texttt{Leaf-Only}) loses compliant items pruned early by beam search \citep{UnderstandingSID}, while hard prefix masking (\texttt{Hard Mask}) discards subtree density and leaves no margin under noisy build labels. Because SID decoding traverses a finite catalog trie, ReqSteer aggregates real descendant items $\mathcal{I}(q_\ell)$ below each internal prefix $q_\ell$ ($\ell<L$) via a tempered log-mean-exp ($\tau=0.25$):
\begin{equation}
\begin{aligned}
V_x(q_\ell\mid H)
&= \tau\log\Bigl[\frac{1}{|\mathcal{I}(q_\ell)|}\sum_{i\in\mathcal{I}(q_\ell)} \\
&\qquad \exp\bigl((b_i+\eta h_i(H))/\tau\bigr)\Bigr].
\end{aligned}
\label{eq:lookahead}
\end{equation}
Real-descendant aggregation preserves within-item attribute co-occurrence for compound requests, and $\tau<1$ forms a smooth maximum favoring dense, high-affinity subtrees.

At each depth $\ell\in\{1,\dots,L\}$, the Executor adds step bonus $g_x(q_\ell\mid H)$ to host log-probabilities before top-$B$ beam selection:
\begin{equation}
\begin{aligned}
S(q_\ell)
&= S(q_{\ell-1})+\log P_\theta(z_\ell\mid H,q_{\ell-1}) \\
&\quad +g_x(q_\ell\mid H),
\end{aligned}
\label{eq:beam-update}
\end{equation}
with $g_x(q_\ell\mid H)=V_x(q_\ell\mid H)$ for $\ell<L$ and $g_x(q_L\mid H)=b_i$ at a unique leaf (no $\eta h_i$ at the leaf). Scores are not renormalized because step-wise renormalization introduces path-dependent normalizers (Appendix~\ref{app:adapters}). Unlike a potential-difference alternative \citep{Ng1999} subtracting $V_x(q_{\ell-1}\mid H)$ (\texttt{Potential Diff.\ ($\Delta V$)}) so intermediate terms cancel, Eq.~\eqref{eq:beam-update} retains prefix potentials, yielding Eq.~\eqref{eq:objective} and higher list-level compliance than \texttt{Potential Diff.\ ($\Delta V$)}, \texttt{Hard Mask}, and \texttt{Leaf-Only} under identical Readers (Section~\ref{sec:exp-ablation}).

\subsection{Co-Visitation History Support}
\label{sec:method-history}

Eq.~\eqref{eq:lookahead} scores prefixes by user-independent compliant density; under large $\lambda$, this cumulative bonus outweighs host log-probability differences between compliant prefixes. ReqSteer therefore reinjects parameter-free collaborative support built solely from binary training interactions $X$ via item co-visitation counts $C=X^\top X$. From up to $m_H\le 10$ newest-first visible items $(H_0,\dots,H_{m_H-1})$, candidate $i$'s support $h_i(H)$ log-compresses the recency-weighted ($0.85^j$, normalized) sum of popularity-smoothed transition ratios $C_{H_j,i}/(C_{H_j,H_j}+5)$ (exact formula in Appendix~\ref{app:adapters}).

During internal look-ahead (Eq.~\eqref{eq:lookahead}), seen items have $h_i(H)$ zeroed and $\eta$ applies only when $D=+1$ ($\eta=0.5$, else $0$). After beam search removes seen items, terminal reranking adds $\alpha h_i(H)$ ($\alpha=1.2$ for $D=+1$, $0.6$ for $D=-1$, $0$ for $D=0$) before selecting the top-20 list (evaluating top 10). Omitting only terminal reranking defines \texttt{w/o Terminal History} (Section~\ref{sec:exp-ablation}).

\subsection{Host Decoding Adapter, Portability, and Complexity}
\label{sec:method-adapter}

Because Eq.~\eqref{eq:beam-update} modifies only next-token log-probabilities, a thin Host Decoding Adapter connects ReqSteer to fixed-length (MiniOneRec \citep{MiniOneRec}, TIGER \citep{TIGER}, LC-Rec \citep{LC-Rec}, OneRec-1.7B \citep{OpenOneRec}), unconstrained (ETEGRec \citep{ETEGRec}, zero off-trie bias), and variable-length hosts (OpenP5 \citep{OpenP5}, end-of-sequence (EOS) leaf edges with native length normalization before $+\alpha h_i(H)$; Appendix~\ref{app:adapters}). Transfer swaps only catalog descriptions, SID trie, and $C$, with no weight updates or re-tuning. The Executor adds no trainable parameters; per unique request, online cost is $K+1$ batched BART-large passes, catalog-linear look-ahead preparation, and step-wise lookups plus reranking over $B$ candidates (Appendix~\ref{app:adapters}).

\section{Experiments}
\label{sec:experiments}

\subsection{Experimental setup}
\label{sec:exp-setup}

\paragraph{Datasets and evaluation protocols.}
We evaluate on MIND-small (MIND~\cite{MINDDataset}), Amazon Beauty (Beauty, 5-core, ratings $\ge 4$~\cite{AmazonReviews}), and MovieLens-25M (ML-25M~\cite{MovieLens25M}), each with $K \in \{29, 25, 28\}$ attributes across three facets (Appendix~\ref{app:setup}). Chronological 80/10/10\% splits test up to 5,000 users per domain on unconditioned next-item prediction (SEQ), positive single-attribute requests (POS, one compliant item in the next three steps), and negative requests (NEG, avoiding a next-item attribute over up to three compliant items).

Build-time labels ($A$) are disjoint from evaluation labels. On MIND and Beauty, $A$ pairs native categories with two facets extracted via \texttt{deepseek-flash-1017} for Reader training, trie indexing, and $\lambda$ calibration. Fixed top-10 lists are scored under \emph{cross-annotation evaluation} ($B$): all 38,741 items are independently reclassified from item text via \texttt{gemini-hydrogen}, a distinct model family that disagrees with $A$ on 19.14\% (MIND) and 19.49\% (Beauty) of items. On ML-25M, $A$ thresholds Tag Genome \citep{TagGenome} at $0.6$; \emph{dual-threshold evaluation} averages metrics scored independently at $0.5$ and $0.7$. Evaluating MIND under $B$ instead of $A$ lowers ReqSteer's all-satisfied rate from $95.3\%$ to $57.3\%$ (Table~\ref{tab:app-label-shift}); $B$ tests automated cross-model re-annotation stability, not human truth.

\paragraph{Metrics.}
Ranking uses NDCG@10 (N) and Recall@10 (R). Satisfaction (Sat) and Violation (Viol, $\downarrow$) average over non-empty lists the valid top-10 fraction with the requested or excluded attribute; All-Satisfied (AllSat, All) and Clean are the fractions of all test queries with non-empty lists achieving 100\% satisfaction or zero violations (empty lists score 0). Dual-Positive (PP) and Mixed-Polarity (PN) Joint and FullPage (Full, all 10 slots compliant) use denominator 10 (blank slots fail), averaging phrasings per history first.

\paragraph{Backbones, baselines, and protocol.}
The frozen host is MiniOneRec on Qwen2.5-0.5B \citep{MiniOneRec,Qwen25} (seed 2026, history $\le 10$, 3-token SIDs, beam width $B = 50$). \emph{Frozen-backbone and standalone baselines} are CRAMER \citep{CRAMER} (RoBERTa-gated hidden states~\cite{RoBERTa}), CTRL-Rec \citep{CTRL-Rec} (post-hoc reranking), and JAM \citep{JAM} (joint retrieval). \emph{Backbone-updating baselines} are DPR \citep{DPR}, RecLM-gen \citep{RecLM-gen} (supervised fine-tuning and reinforcement learning, SFT+RL), and MHP \citep{MHP} (joint multi-head priors sharing ReqSteer's Reader at inference). Only ReqSteer, Hard Mask, and MHP's prior heads read $A$ at inference. Tables report three-Reader-seed means (2026--2028); significance claims rest strictly on 4,000-resample paired-bootstrap 95\% confidence intervals (CIs). Hyperparameters (ML-25M $\lambda_- \in \{4, 4, 8\}$ vs.\ $32/8$ elsewhere) appear in Appendix~\ref{app:baselines-details}.

\subsection{Comparison with frozen-backbone and independent baselines}
\label{sec:exp-frozen}

\begin{table*}[!tb]
  \caption{Frozen-backbone and standalone baselines under cross-annotation ($B$, MIND/Beauty) and dual-threshold ($0.5/0.7$, ML-25M) evaluation at cutoff 10 (Viol$\downarrow$; shaded bold marks the best unrounded mean per domain; Beauty NEG $n = 274$).}
  \label{tab:frozen}
  \centering
  \small
  \begin{tabularx}{\textwidth}{@{}>{\hsize=2.4\hsize\raggedright\arraybackslash}X*{10}{>{\hsize=0.86\hsize\raggedleft\arraybackslash}X}@{}}
  \toprule
  \rowcolor{FrozenHeader}
  Method & \multicolumn{2}{c}{SEQ} & \multicolumn{4}{c}{POS} & \multicolumn{4}{c}{NEG} \\
  \cmidrule(lr){2-3}\cmidrule(lr){4-7}\cmidrule(lr){8-11}
  \rowcolor{FrozenHeader}
    & N$\uparrow$ & R$\uparrow$ & Sat$\uparrow$ & All$\uparrow$ & N$\uparrow$ & R$\uparrow$ & Viol$\downarrow$ & Clean$\uparrow$ & N$\uparrow$ & R$\uparrow$ \\
  \midrule
  \rowcolor{FrozenSection}\multicolumn{11}{c}{\textbf{MIND}} \\
  \midrule
  \rowcolor{FrozenRow}
  ReqSteer (ours) & 0.0527 & 0.0986 & \frozenbest{0.901} & \frozenbest{0.573} & \frozenbest{0.1276} & \frozenbest{0.2188} & 0.062 & 0.760 & \frozenbest{0.0329} & \frozenbest{0.0500} \\
  CRAMER & 0.0527 & 0.0986 & 0.775 & 0.315 & 0.1018 & 0.1714 & 0.112 & 0.452 & 0.0321 & 0.0497 \\
  CTRL-Rec & \frozenbest{0.0532} & \frozenbest{0.0996} & 0.718 & 0.282 & 0.0940 & 0.1622 & \frozenbest{0.037} & \frozenbest{0.855} & 0.0155 & 0.0245 \\
  JAM & 0.0381 & 0.0723 & 0.377 & 0.030 & 0.0405 & 0.0742 & 0.217 & 0.280 & 0.0227 & 0.0345 \\
  \midrule
  \rowcolor{FrozenSection}\multicolumn{11}{c}{\textbf{Beauty}} \\
  \midrule
  \rowcolor{FrozenRow}
  ReqSteer (ours) & 0.0054 & \frozenbest{0.0116} & \frozenbest{0.899} & \frozenbest{0.690} & \frozenbest{0.0348} & \frozenbest{0.0640} & \frozenbest{0.037} & \frozenbest{0.906} & \frozenbest{0.0119} & \frozenbest{0.0195} \\
  CRAMER & 0.0054 & \frozenbest{0.0116} & 0.845 & 0.582 & 0.0292 & 0.0538 & 0.118 & 0.619 & 0.0068 & 0.0144 \\
  CTRL-Rec & \frozenbest{0.0055} & \frozenbest{0.0116} & 0.545 & 0.307 & 0.0121 & 0.0235 & 0.056 & 0.891 & 0.0012 & 0.0032 \\
  JAM & 0.0025 & 0.0051 & 0.364 & 0.075 & 0.0024 & 0.0053 & 0.369 & 0.253 & 0.0000 & 0.0000 \\
  \midrule
  \rowcolor{FrozenSection}\multicolumn{11}{c}{\textbf{ML-25M}} \\
  \midrule
  \rowcolor{FrozenRow}
  ReqSteer (ours) & \frozenbest{0.0730} & \frozenbest{0.1352} & \frozenbest{0.959} & \frozenbest{0.795} & \frozenbest{0.2617} & \frozenbest{0.4478} & \frozenbest{0.003} & \frozenbest{0.980} & \frozenbest{0.0633} & \frozenbest{0.1019} \\
  CRAMER & \frozenbest{0.0730} & \frozenbest{0.1352} & 0.904 & 0.624 & 0.1964 & 0.3470 & 0.074 & 0.583 & 0.0453 & 0.0757 \\
  CTRL-Rec & 0.0722 & 0.1344 & 0.670 & 0.247 & 0.1785 & 0.3026 & 0.006 & 0.973 & 0.0275 & 0.0440 \\
  JAM & 0.0535 & 0.1069 & 0.587 & 0.093 & 0.1244 & 0.2257 & 0.315 & 0.161 & 0.0302 & 0.0542 \\
  \bottomrule
  \end{tabularx}
\end{table*}

Among frozen-backbone and standalone controllers (Table~\ref{tab:frozen}), CRAMER violates $5.0$--$8.0$ percentage points (pp) more often than ReqSteer while trailing on ranking, whereas CTRL-Rec lowers MIND violation ($3.7\%$ vs.\ $6.2\%$) by halving NEG NDCG@10 ($0.0155$ vs.\ $0.0329$) and trailing sharply on positive satisfaction. ReqSteer attains the highest positive satisfaction and ranking accuracy in every domain and lowest violation on Beauty and ML-25M without accessing host states.

\subsection{Comparison with methods that update the backbone}
\label{sec:exp-trained}

\begin{table*}[!tb]
  \caption{Backbone-updating baselines under identical protocols. ReqSteer is repeated as a frozen reference; MHP shares ReqSteer's domain Reader at inference.}
  \label{tab:trained}
  \centering
  \small
  \begin{tabularx}{\textwidth}{@{}>{\hsize=2.4\hsize\raggedright\arraybackslash}X*{10}{>{\hsize=0.86\hsize\raggedleft\arraybackslash}X}@{}}
  \toprule
  \rowcolor{FrozenHeader}
  Method & \multicolumn{2}{c}{SEQ} & \multicolumn{4}{c}{POS} & \multicolumn{4}{c}{NEG} \\
  \cmidrule(lr){2-3}\cmidrule(lr){4-7}\cmidrule(lr){8-11}
  \rowcolor{FrozenHeader}
    & N$\uparrow$ & R$\uparrow$ & Sat$\uparrow$ & All$\uparrow$ & N$\uparrow$ & R$\uparrow$ & Viol$\downarrow$ & Clean$\uparrow$ & N$\uparrow$ & R$\uparrow$ \\
  \midrule
  \rowcolor{FrozenSection}\multicolumn{11}{c}{\textbf{MIND}} \\
  \midrule
  \rowcolor{FrozenRow}
  ReqSteer (ours) & 0.0527 & 0.0986 & 0.901 & 0.573 & 0.1276 & 0.2188 & \frozenbest{0.062} & \frozenbest{0.760} & 0.0329 & 0.0500 \\
  DPR & \frozenbest{0.0612} & \frozenbest{0.1161} & 0.287 & 0.018 & 0.0577 & 0.1064 & 0.215 & 0.271 & \frozenbest{0.0346} & \frozenbest{0.0553} \\
  RecLM-gen & 0.0534 & 0.1021 & 0.812 & 0.389 & 0.1139 & 0.1973 & 0.148 & 0.458 & 0.0332 & 0.0527 \\
  MHP & 0.0601 & 0.1135 & \frozenbest{0.905} & \frozenbest{0.601} & \frozenbest{0.1472} & \frozenbest{0.2547} & 0.070 & 0.745 & 0.0319 & 0.0500 \\
  \midrule
  \rowcolor{FrozenSection}\multicolumn{11}{c}{\textbf{Beauty}} \\
  \midrule
  \rowcolor{FrozenRow}
  ReqSteer (ours) & 0.0054 & 0.0116 & 0.899 & 0.690 & \frozenbest{0.0348} & \frozenbest{0.0640} & 0.037 & \frozenbest{0.906} & \frozenbest{0.0119} & \frozenbest{0.0195} \\
  DPR & 0.0049 & 0.0098 & 0.359 & 0.078 & 0.0065 & 0.0137 & 0.154 & 0.408 & 0.0062 & 0.0120 \\
  RecLM-gen & \frozenbest{0.0058} & \frozenbest{0.0124} & 0.773 & 0.398 & 0.0172 & 0.0343 & 0.118 & 0.616 & 0.0049 & 0.0095 \\
  MHP & 0.0044 & 0.0083 & \frozenbest{0.914} & \frozenbest{0.709} & 0.0225 & 0.0417 & \frozenbest{0.035} & 0.880 & 0.0047 & 0.0089 \\
  \midrule
  \rowcolor{FrozenSection}\multicolumn{11}{c}{\textbf{ML-25M}} \\
  \midrule
  \rowcolor{FrozenRow}
  ReqSteer (ours) & 0.0730 & 0.1352 & \frozenbest{0.959} & \frozenbest{0.795} & \frozenbest{0.2617} & \frozenbest{0.4478} & \frozenbest{0.003} & \frozenbest{0.980} & \frozenbest{0.0633} & \frozenbest{0.1019} \\
  DPR & \frozenbest{0.0823} & \frozenbest{0.1505} & 0.192 & 0.000 & 0.0769 & 0.1434 & 0.167 & 0.306 & 0.0511 & 0.0858 \\
  RecLM-gen & 0.0731 & 0.1395 & 0.830 & 0.568 & 0.1825 & 0.3095 & 0.125 & 0.476 & 0.0512 & 0.0861 \\
  MHP & 0.0663 & 0.1243 & 0.949 & 0.769 & 0.2404 & 0.4017 & 0.008 & 0.944 & 0.0509 & 0.0847 \\
  \bottomrule
  \end{tabularx}
\end{table*}

Table~\ref{tab:trained} isolates backbone-update trade-offs. DPR boosts SEQ on MIND and ML-25M while rarely meeting requests ($\text{AllSat} \le 7.8\%$), and RecLM-gen trails ReqSteer on every compliance metric. MHP shares ReqSteer's Reader while retraining the backbone with multi-head priors: it leads MIND positive metrics and Beauty Sat, AllSat, and Viol, shifting SEQ NDCG@10 unevenly ($+13.9\%$ MIND, $-18.8\%$ Beauty, $-9.2\%$ ML-25M). Keeping host weights frozen, ReqSteer beats MHP on all eight ML-25M request metrics (at both $0.5$ and $0.7$; Table~\ref{tab:app-ml25m-cuts}) and all four ranking metrics plus Clean on Beauty ($+55.0\%$ POS N; Beauty NEG $n = 274$).

\subsection{Compositional dual-condition steering}
\label{sec:exp-compositional}

\begin{table*}[!tb]
  \caption{Compositional Dual-Positive (PP) and Mixed-Polarity (PN) control on MIND without extra training (100\% fill; denominator 10). Only MIND Standard includes seen pairs; Reader diagnostics appear in Table~\ref{tab:app-reader-recog}.}
  \label{tab:compositional}
  \centering
  \small
  \begin{tabularx}{\textwidth}{@{}>{\hsize=2.2\hsize\raggedright\arraybackslash}X*{6}{>{\hsize=0.80\hsize\raggedleft\arraybackslash}X}@{}}
  \toprule
  \rowcolor{FrozenHeader}
  Method & \multicolumn{3}{c}{Dual-Positive (PP)} & \multicolumn{3}{c}{Mixed-Polarity (PN)} \\
  \cmidrule(lr){2-4}\cmidrule(lr){5-7}
  \rowcolor{FrozenHeader}
    & Joint$\uparrow$ & Full$\uparrow$ & N$\uparrow$ & Joint$\uparrow$ & Full$\uparrow$ & N$\uparrow$ \\
  \midrule
  \rowcolor{FrozenSection}\multicolumn{7}{c}{\textbf{MIND Standard}} \\
  \midrule
  \rowcolor{FrozenRow}
  ReqSteer (ours) & \frozenbest{0.815} & \frozenbest{0.250} & \frozenbest{0.2591} & \frozenbest{0.892} & \frozenbest{0.489} & \frozenbest{0.1512} \\
  CRAMER & 0.258 & 0.001 & 0.1207 & 0.220 & 0.003 & 0.0587 \\
  JAM & 0.152 & 0.000 & 0.0492 & 0.147 & 0.001 & 0.0286 \\
  No Control & 0.029 & 0.000 & 0.0234 & 0.112 & 0.001 & 0.0322 \\
  \midrule
  \rowcolor{FrozenSection}\multicolumn{7}{c}{\textbf{MIND Held-Out Short}} \\
  \midrule
  \rowcolor{FrozenRow}
  ReqSteer (ours) & \frozenbest{0.821} & \frozenbest{0.179} & \frozenbest{0.2522} & \frozenbest{0.877} & \frozenbest{0.425} & \frozenbest{0.1316} \\
  CRAMER & 0.288 & 0.000 & 0.1351 & 0.136 & 0.001 & 0.0317 \\
  JAM & 0.182 & 0.001 & 0.0543 & 0.118 & 0.000 & 0.0145 \\
  No Control & 0.027 & 0.000 & 0.0239 & 0.071 & 0.000 & 0.0148 \\
  \midrule
  \rowcolor{FrozenSection}\multicolumn{7}{c}{\textbf{MIND Indirect Paraphrase}} \\
  \midrule
  \rowcolor{FrozenRow}
  ReqSteer (ours) & \frozenbest{0.451} & \frozenbest{0.065} & \frozenbest{0.1779} & \frozenbest{0.449} & \frozenbest{0.141} & \frozenbest{0.0976} \\
  CRAMER & 0.298 & 0.002 & 0.1300 & 0.233 & 0.008 & 0.0726 \\
  JAM & 0.126 & 0.000 & 0.0607 & 0.190 & 0.001 & 0.0597 \\
  No Control & 0.042 & 0.000 & 0.0288 & 0.179 & 0.002 & 0.0454 \\
  \bottomrule
  \end{tabularx}
\end{table*}

Without extra training (Table~\ref{tab:compositional}), ReqSteer beats No Control, JAM, and CRAMER on all 24/24 Joint, FullPage, N, and R comparisons across the six MIND dual-condition settings (every user- or pair-grouped 95\% CI exceeds zero). On FullPage, baselines stay under $0.8\%$, while ReqSteer reaches $17.9\%$--$48.9\%$ on Standard and Held-Out Short, including unseen pairs. On matched MIND histories ($1{,}915$ PP, $1{,}671$ PN), indirect paraphrases cut Joint from $83.6\%$ to $45.1\%$ (PP) and $90.3\%$ to $44.9\%$ (PN). Reader diagnostics (Table~\ref{tab:app-reader-recog}) show why compliance halves instead of collapsing: on MIND indirect paraphrases, Exact Match ($7.2\%$--$20.2\%$) and Count Accuracy ($7.2\%$--$22.8\%$) drop while Signed F1 stays at $68.3\%$--$68.9\%$, consistent with catching one implicit condition (Beauty and ML-25M Reader diagnostics appear in Table~\ref{tab:app-reader-recog}).

\subsection{Transfer across frameworks and datasets}
\label{sec:exp-transfer}

\begin{table*}[!tb]
  \caption{Zero-retraining transfer reusing frozen MIND Readers and $\lambda = 32/8$ (swapping only target attribute descriptions, SID trie, and co-visitations). CRAMER is trained per target; in-domain ReqSteer appears in Table~\ref{tab:frozen}.}
  \label{tab:transfer}
  \centering
  \small
  \begin{tabularx}{\textwidth}{@{}>{\hsize=2.2\hsize\raggedright\arraybackslash}X>{\hsize=1.3\hsize\raggedright\arraybackslash}X*{10}{>{\hsize=0.85\hsize\raggedleft\arraybackslash}X}@{}}
  \toprule
  Setup & Method & \shortstack{SEQ\\N} & \shortstack{SEQ\\R} & \shortstack{POS\\Sat} & \shortstack{POS\\All} & \shortstack{POS\\N} & \shortstack{POS\\R} & \shortstack{NEG\\Viol} & \shortstack{NEG\\Clean} & \shortstack{NEG\\N} & \shortstack{NEG\\R} \\
  \midrule
  TIGER / MIND & ReqSteer & \textbf{0.0748} & \textbf{0.1379} & \textbf{0.901} & \textbf{0.573} & \textbf{0.1461} & \textbf{0.2471} & \textbf{0.062} & \textbf{0.767} & 0.0389 & 0.0597 \\
  TIGER / MIND & CRAMER & \textbf{0.0748} & \textbf{0.1379} & 0.478 & 0.048 & 0.0861 & 0.1470 & 0.188 & 0.358 & \textbf{0.0406} & \textbf{0.0620} \\
  \midrule
  LC-Rec / MIND & ReqSteer & \textbf{0.0738} & \textbf{0.1335} & \textbf{0.900} & \textbf{0.565} & \textbf{0.1408} & \textbf{0.2412} & \textbf{0.063} & \textbf{0.757} & \textbf{0.0389} & \textbf{0.0606} \\
  LC-Rec / MIND & CRAMER & \textbf{0.0738} & \textbf{0.1335} & 0.541 & 0.110 & 0.0579 & 0.0970 & 0.166 & 0.311 & 0.0204 & 0.0329 \\
  \midrule
  ETEGRec / MIND & ReqSteer & \textbf{0.1029} & \textbf{0.1824} & \textbf{0.902} & \textbf{0.565} & \textbf{0.1696} & \textbf{0.2800} & \textbf{0.062} & \textbf{0.760} & 0.0489 & 0.0760 \\
  ETEGRec / MIND & CRAMER & \textbf{0.1029} & \textbf{0.1824} & 0.420 & 0.028 & 0.1081 & 0.1781 & 0.195 & 0.293 & \textbf{0.0529} & \textbf{0.0824} \\
  \midrule
  OneRec-1.7B / MIND & ReqSteer & \textbf{0.0545} & \textbf{0.1060} & \textbf{0.904} & \textbf{0.585} & \textbf{0.1256} & \textbf{0.2128} & \textbf{0.073} & \textbf{0.724} & 0.0327 & 0.0529 \\
  OneRec-1.7B / MIND & CRAMER & \textbf{0.0545} & \textbf{0.1060} & 0.735 & 0.254 & 0.1112 & 0.1891 & 0.130 & 0.407 & \textbf{0.0409} & \textbf{0.0635} \\
  \midrule
  OpenP5 / MIND & ReqSteer & \textbf{0.0261} & \textbf{0.0511} & \textbf{0.900} & \textbf{0.573} & \textbf{0.0976} & \textbf{0.1657} & \textbf{0.061} & \textbf{0.746} & \textbf{0.0225} & \textbf{0.0340} \\
  OpenP5 / MIND & CRAMER & \textbf{0.0261} & \textbf{0.0511} & 0.300 & 0.007 & 0.0235 & 0.0423 & 0.191 & 0.265 & 0.0068 & 0.0111 \\
  \midrule
  MIND $\to$ Beauty & ReqSteer & \textbf{0.0054} & \textbf{0.0116} & 0.825 & \textbf{0.625} & 0.0249 & 0.0452 & \textbf{0.051} & \textbf{0.867} & \textbf{0.0117} & \textbf{0.0183} \\
  MIND $\to$ Beauty & CRAMER & \textbf{0.0054} & \textbf{0.0116} & \textbf{0.845} & 0.582 & \textbf{0.0292} & \textbf{0.0538} & 0.118 & 0.619 & 0.0068 & 0.0144 \\
  \midrule
  MIND $\to$ ML-25M & ReqSteer & \textbf{0.0730} & \textbf{0.1352} & \textbf{0.908} & \textbf{0.729} & \textbf{0.2264} & \textbf{0.3872} & \textbf{0.018} & \textbf{0.935} & \textbf{0.0613} & \textbf{0.0971} \\
  MIND $\to$ ML-25M & CRAMER & \textbf{0.0730} & \textbf{0.1352} & 0.904 & 0.624 & 0.1964 & 0.3470 & 0.074 & 0.583 & 0.0453 & 0.0757 \\
  \bottomrule
  \end{tabularx}
\end{table*}

We transfer frozen MIND Readers ($\lambda = 32/8$) across five MIND hosts (TIGER, LC-Rec, ETEGRec, OneRec-1.7B, OpenP5~\cite{TIGER,LC-Rec,ETEGRec,OpenOneRec,OpenP5}) and across domains on MiniOneRec 0.5B (Table~\ref{tab:transfer}). Across all five MIND hosts (unconstrained ETEGRec at $100.0\%$ POS / $99.8\%$ NEG fill; variable-length OpenP5), ReqSteer holds Sat at $90.0\%$--$90.4\%$, while host-trained CRAMER spans $30.0\%$--$73.5\%$ ($77.5\%$ on MiniOneRec 0.5B) yet keeps higher NEG ranking on TIGER, ETEGRec, and OneRec-1.7B. Across domains without $\lambda$ tuning, transferred ReqSteer beats target-trained CRAMER on all ML-25M metrics and on Beauty list purity and NEG ranking (CRAMER keeps higher Beauty Sat and POS ranking); in-domain Readers widen margins via domain training and ML-25M's $\lambda_-$ (Table~\ref{tab:frozen}).

\subsection{Reader and Executor ablations}
\label{sec:exp-ablation}

\begin{table*}[!tb]
  \caption{Beauty Reader and Executor ablations ($\text{SEQ N} = 0.0054, \text{R} = 0.0116$, $B = 50$). Oracle + Full is an italicized reference; MIND and ML-25M ablations appear in Table~\ref{tab:app-ablation-other}.}
  \label{tab:ablation}
  \centering
  \small
  \begin{tabularx}{\textwidth}{@{}>{\hsize=1.7\hsize\raggedright\arraybackslash}X>{\hsize=1.7\hsize\raggedright\arraybackslash}X*{6}{>{\hsize=0.7666667\hsize\raggedleft\arraybackslash}X}@{}}
  \toprule
  Reader & Executor & Sat$\uparrow$ & AllSat$\uparrow$ & POS N$\uparrow$ & Viol$\downarrow$ & Clean$\uparrow$ & NEG N$\uparrow$ \\
  \midrule
  No Control & Backbone & 0.161 & 0.025 & 0.0043 & 0.256 & 0.412 & 0.0070 \\
  Oracle (ref.) & Full & \textit{0.933} & \textit{0.720} & \textit{0.0357} & \textit{0.013} & \textit{0.938} & \textit{0.0124} \\
  Zero-Shot NLI & Full & 0.540 & 0.315 & 0.0127 & 0.116 & 0.668 & 0.0085 \\
  \midrule
  BART-MNLI & Leaf-Only & 0.544 & 0.338 & 0.0179 & 0.056 & 0.844 & 0.0118 \\
  BART-MNLI & Hard Mask & 0.899 & 0.680 & 0.0319 & 0.049 & 0.865 & 0.0119 \\
  BART-MNLI & Potential Diff. ($\Delta V$) & 0.895 & 0.674 & 0.0326 & 0.043 & 0.877 & \textbf{0.0134} \\
  BART-MNLI & w/o Terminal History & \textbf{0.900} & \textbf{0.692} & 0.0295 & 0.041 & 0.894 & 0.0109 \\
  BART-MNLI & Full (ReqSteer) & 0.899 & 0.690 & \textbf{0.0348} & \textbf{0.037} & \textbf{0.906} & 0.0119 \\
  \bottomrule
  \end{tabularx}
\end{table*}

\paragraph{Cumulative Descendant Look-Ahead.}
Table~\ref{tab:ablation} isolates Reader training and Executor choices on Beauty (MIND and ML-25M in Table~\ref{tab:app-ablation-other}). Training the natural language inference (NLI) Reader closes most of the gap to Oracle. Under the same Reader ($B = 50$), \texttt{Leaf-Only} loses over half of all-satisfied lists in every domain ($51\%$ Beauty, $54\%$ MIND, $65\%$ ML-25M) as beam search prunes compliant subtrees early. \texttt{Hard Mask} on build labels $A$ recovers most of this loss, yet \texttt{Full} beats \texttt{Hard Mask} on all 12/12 compliance means (20/24 metrics), with all six paired-bootstrap 95\% CIs strictly positive ($\Delta$AllSat $+0.82$--$+1.45$~pp, $\Delta$Clean $+1.13$--$+4.33$~pp), consistent with soft scoring tolerating label disagreement. \texttt{Hard Mask} edges out MIND POS ($0.1318$ vs.\ $0.1276$ N) and ML-25M NEG ($0.0654$ vs.\ $0.0633$ N) ranking. Cumulative \texttt{Full} beats parent-subtracted \texttt{Potential Diff. ($\Delta V$)} on all 12/12 compliance means (17/24 overall) with small, consistent margins.

\paragraph{Co-Visitation History Support.}
\label{sec:exp-history}
Comparing \texttt{w/o Terminal History} (keeping $\eta h_i(H)$ inside look-ahead, dropping only $+\alpha h_i(H)$) against \texttt{Full} shows that when look-ahead bonuses dominate host log-probability gaps (Section~\ref{sec:method-history}), terminal history lifts POS and NEG ranking on Beauty ($+18.0\%$ POS N; NEG $n = 274$) and ML-25M ($+3.4\%$ POS, $+10.8\%$ NEG N) plus MIND NEG ($+4.2\%$), at a slight cost to MIND POS ($-2.5\%$) and MIND/ML-25M compliance.

\subsection{Why decouple request reading from the backbone?}
\label{sec:exp-reading}

\begin{table}[!tb]
  \caption{NEG violation on held-out idioms vs.\ standard templates on MIND (3-seed mean $\pm$ standard deviation, SD; full diagnostics in Appendix~\ref{app:reading-diagnostics}).}
  \label{tab:reading-summary}
  \centering
  \small
  \begin{tabularx}{\columnwidth}{@{}>{\raggedright\arraybackslash}Xrr@{}}
  \toprule
  Method & 6 idioms & Other 14 \\
  \midrule
  Prompt fine-tuning & $0.570 \pm 0.075$ & $0.026 \pm 0.004$ \\
  Attribute-embedding control & $0.644 \pm 0.023$ & $0.008 \pm 0.002$ \\
  CRAMER & $0.055 \pm 0.019$ & $0.038 \pm 0.012$ \\
  ReqSteer, zero-shot NLI & 0.117 & 0.022 \\
  ReqSteer, BART-MNLI Reader & $0.049 \pm 0.051$ & $0.000 \pm 0.000$ \\
  \bottomrule
  \end{tabularx}
\end{table}

To test whether sequential tuning degrades language comprehension, we evaluate 20 negative templates on the standalone MIND topic split (1,259 queries across six informal idioms such as \emph{``hold the\dots''}; 3,070 across 14 standard templates; Table~\ref{tab:reading-summary}). Diagnostic backbone-tuned controllers fit standard templates ($0.8\%$--$2.6\%$ Viol) but jump to $57.0\% \pm 7.5\%$ and $64.4\% \pm 2.3\%$ on unseen idioms. Linear probing of pre-SID hidden states on attribute-embedding control reaches $100.0\%$ polarity accuracy on standard negative templates ($99.97\%$ split heads) while dropping from $67.6\%$ (frozen) to $40.0\%$ ($38.6\%$ split heads) on unseen idioms, consistent with overfitting surface cues (Appendix~\ref{app:reading-diagnostics}). Decoupled readers avoid this collapse ($5.5\% \pm 1.9\%$ CRAMER; $4.9\% \pm 5.1\%$ ReqSteer, $95.1\% \pm 5.0\%$ idiom accuracy), though overlapping three-seed SDs separate decoupled reading from backbone tuning rather than from each other.

\subsection{Sensitivity to control strength}
\label{sec:exp-sensitivity}

\begin{figure}[!tb]
  \centering
  \includegraphics[width=\columnwidth]{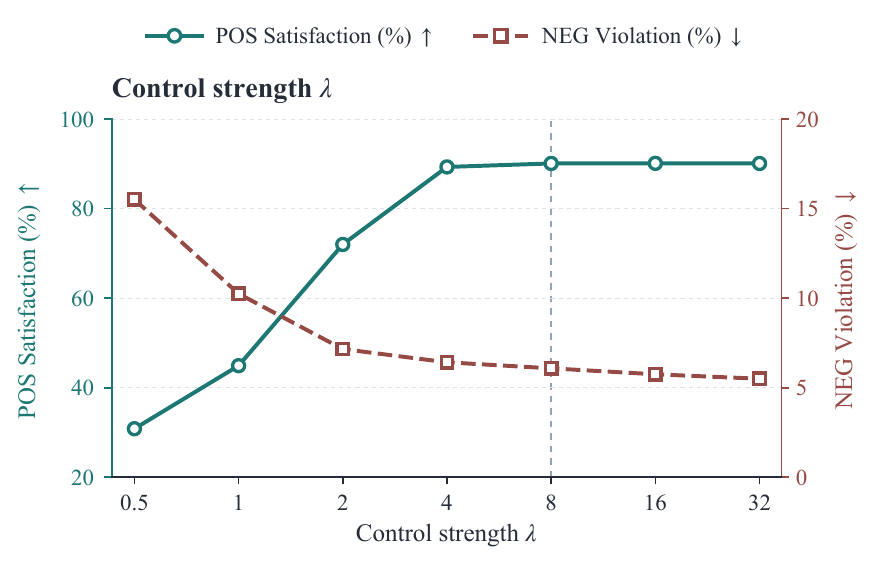}
  \caption{Shared control strength $\lambda$ on MIND (cross-annotation $B$, three Reader seeds). Solid circles show POS satisfaction (plateauing by $\lambda = 8$); dashed squares show NEG violation (tapering slightly to $\lambda = 32$).}
  \label{fig:sensitivity}
\end{figure}

Figure~\ref{fig:sensitivity} sweeps shared $\lambda$ on MIND. Positive satisfaction plateaus by $\lambda = 8$, while violation tapers slowly from $6.1\%$ ($\lambda = 8$) to $5.5\%$ ($\lambda = 32$), leaving a small violation reduction unused at build-calibrated $\lambda_- = 8$. Beam width ($B = 10$ leaves incomplete lists; $B \ge 20$ saturates) and 12 Reader budgets ($1.1$~pp Sat, $1.7$~pp Viol) appear in Appendix~\ref{app:reader-settings} (Figures~\ref{fig:reader-sensitivity}--\ref{fig:beam-sensitivity}). Reusing frozen MIND Readers ($\lambda = 32/8$) across 0.5B--3B MiniOneRec hosts holds ReqSteer steady ($90.1\%$ Sat, $6.2\%$--$6.3\%$ Viol), while single-seed CRAMER loses compliance at 3B yet keeps higher NEG ranking at 1.5B--3B (Appendix~\ref{app:backbone-size}, Figure~\ref{fig:backbone-size}).

\FloatBarrier
\section{Conclusion}
\label{sec:conclusion}

ReqSteer decouples natural-language request reading from decoding-time control for semantic-ID generative recommenders. Training a Compositional Request Reader via textual entailment without recommendation gradients avoids the negation erosion seen under diagnostic backbone tuning and handles simultaneous positive and negative constraints. Because SIDs form a finite catalog trie, Cumulative Descendant Look-Ahead aggregates attribute affinity over real descendants at each internal depth to mitigate early beam pruning, while Co-Visitation History Support reinjects user collaborative evidence to address user-agnostic tie-breaking. Interfacing strictly through next-token log-probabilities and trie edges leaves unconditioned predictions unchanged and provides Portability without Retraining.

Under cross-annotation and dual-threshold evaluation on MIND, Amazon Beauty, and ML-25M, ReqSteer attains the highest positive satisfaction among frozen-backbone controllers in all three domains, surpasses a backbone-retrained controller sharing the same Reader on every ML-25M request metric and every Beauty ranking metric, improves joint satisfaction across all six MIND dual-condition groups, and transfers without retraining across five target backbones and two domains. Scaling to larger attribute schemas and implicit multi-clause paraphrases remains the main direction for future work.

\section*{Limitations}
\label{sec:limitations}

ReqSteer operates over closed catalog schemas ($K \in \{25, 28, 29\}$ values across three facets) and predicts $m \in \{0, 1, 2\}$ active preferences; sub-category exclusions, out-of-schema queries, and three-or-more condition requests were not evaluated. Reading each unique request executes $K + 1$ batched BART-large cross-encoder passes before $O(|\mathcal{I}|(K + L))$ look-ahead preparation; wall-clock latency was not benchmarked, and scaling to hundreds or thousands of attributes may require lightweight pre-filtering or distilled multi-label heads.

Cross-annotation evaluation on MIND and Beauty re-annotates items with \texttt{gemini-hydrogen} (roughly 19\% item disagreement with \texttt{deepseek-flash-1017} build labels A), and ML-25M uses same-source Tag Genome cutoffs (0.5 and 0.7). Although A and B come from distinct model families (DeepSeek vs.\ Gemini), they still measure automated cross-model label stability rather than human judgments. Unlike interaction-only baselines, ReqSteer accesses catalog tags and training co-visitations at inference. All prompts are benchmark-constructed, and indirect paraphrases roughly halve joint compliance on matched MIND histories. Finally, main, ablation, and transfer tables report three-Reader-seed means on one host checkpoint (paired-bootstrap intervals cover Hard Mask and dual-condition comparisons), and the cumulative rule and primary ablation domain were finalized after early comparisons (all three domains appear in Table~\ref{tab:ablation} and the Appendix).

\bibliographystyle{ACM-Reference-Format}
\bibliography{references}

\FloatBarrier
% Keep appendix pages out of end-of-paper column balancing.
% These commands run only when the host template provides them.
% Folios are handled uniformly by \pagestyle{plain} (no \fancyfoot override needed).
\ifdefined\nobalance
  \nobalance
\fi
\ifdefined\raggedend
  \raggedend
\fi

\appendix
\renewcommand{\thetable}{A\arabic{table}}
\renewcommand{\theHtable}{A\arabic{table}}
\setcounter{table}{0}
\renewcommand{\thefigure}{A\arabic{figure}}
\renewcommand{\theHfigure}{A\arabic{figure}}
\setcounter{figure}{0}
\renewcommand{\theequation}{A\arabic{equation}}
\renewcommand{\theHequation}{A\arabic{equation}}
\setcounter{equation}{0}

\section{Datasets and Implementation Details}
\label{app:dataset-set}
\label{app:setup}

\subsection{Datasets, Attributes, and Requests}
\label{app:datasets-details}

Table~\ref{tab:datasets} summarizes the processed benchmarks: MIND-small \citep{MINDDataset}, Amazon Beauty (5-core, ratings $\ge 4$) \citep{AmazonReviews}, and MovieLens-25M \citep{MovieLens25M}. Each catalog has three facets: MIND (29 values: 13 topics, 8 tones, 8 formats), Beauty (25 requestable values: 11 categories, 7 benefits, 7 forms; ``general'' and ``liquid'' are excluded from requests), and ML-25M (28 values: 14 genres, 7 moods, 7 work forms).

Under the 80/10/10\% chronological split (up to 5,000 test users, at most one anchor per user and task), POS targets one compliant item appearing within the next three items, while NEG avoids an attribute of the immediate next item and evaluates against up to three subsequent compliant items (omitting anchors without compliant targets, giving 274 NEG requests on Beauty). For MIND and Beauty, build-time labels (A) combine native categories with two facets from single-choice classification with \texttt{deepseek-flash-1017} \citep{DeepSeekV3}. Cross-annotation evaluation (B) independently re-classifies all 38,741 MIND and Beauty items from item text alone using \texttt{gemini-hydrogen} (a distinct Gemini model family), disagreeing with A on 1,313/6,860 MIND (19.14\%) and 6,213/31,881 Beauty (19.49\%) items. On ML-25M, Tag Genome \citep{TagGenome} cutoff $0.6$ constructs A, while dual-threshold evaluation scores fixed lists independently at cutoffs $0.5$ and $0.7$ and averages resulting metrics equally ($0.5\,m_{0.5}+0.5\,m_{0.7}$).

\begin{table}[t]
  \centering
  \caption{\textbf{Statistics of processed datasets and eligible test requests.}}
  \label{tab:datasets}
  \footnotesize
  \setlength{\tabcolsep}{3.5pt}
  \begin{tabular}{lrrrrrr}
    \toprule
    Dataset & Users & Items & $K$ & SEQ & POS & NEG \\
    \midrule
    MIND & 15,953 & 6,860 & 29 & 4,990 & 4,974 & 4,174 \\
    Beauty & 57,201 & 31,881 & 25 & 5,000 & 4,319 & 274 \\
    ML-25M & 19,997 & 6,812 & 28 & 5,000 & 4,913 & 4,057 \\
    \bottomrule
  \end{tabular}
\end{table}

\subsection{Implementation and Baseline Details}
\label{app:baselines-details}

Our primary host is frozen MiniOneRec (Qwen2.5-0.5B, seed 2026) \citep{MiniOneRec,Qwen25} with history length $\le 10$, 3-token SIDs ($L=3$) plus forced suffix tokens, beam width $B=50$, top-20 retained, and top-10 evaluated. Per domain, we train three BART-large-MNLI Readers (407M, seeds 2026--2028) using AdamW (base learning rate (LR) $10^{-5}$, output head LR $2\times 10^{-4}$, weight decay $0.01$, 6\% linear warmup, linear decay to $0.1\times$, batch size 64, gradient clip $1.0$, 3 epochs). Look-ahead uses $\tau=0.25$; history support uses decay $0.85$, smoothing $+5$, scale $1000$, and direction-routed scales: positive-led ($D=+1$) uses $\lambda_+=32$, $\eta_+=0.5$, $\alpha_+=1.2$; negative-led ($D=-1$) uses $\eta_-=0$, $\alpha_-=0.6$, with $\lambda_-=8$ on MIND, Beauty, ML-25M seed 2028, and all transfer/scale runs, and $\lambda_-=4$ on in-domain ML-25M seeds 2026--2027 (calibrated on A validation).

All baselines share the 3-token SID protocol and identical test sets: JAM \citep{JAM} performs joint user--request embedding retrieval; CTRL-Rec \citep{CTRL-Rec} reranks top-500 frozen-host candidates; CRAMER \citep{CRAMER} trains request-conditioned gating on frozen-host states (3 seeds in main/transfer; seed 2026 in scale sweep); DPR \citep{DPR} fine-tunes the backbone with prepended requests; RecLM-gen \citep{RecLM-gen} runs supervised fine-tuning and reinforcement learning (SFT+RL) on SID actions; and MHP \citep{MHP} jointly trains attribute prior heads with the backbone while sharing ReqSteer's same-seed trained domain Reader at inference.

\section{Mathematical and Adapter Details}
\label{app:math}

\subsection{Reader Multi-Task Training and Policy Selection}
\label{app:reader-training}

Each training pair uses standard BART sentence-pair format (\texttt{<s> request </s></s> This text is about \{name\}. </s>}, max 128 tokens) pooled at the final EOS token. From three-way attribute logits $o_v=(o_{v,0},o_{v,+},o_{v,-})$ and count logits $o^{\mathrm{cnt}}=(o^{\mathrm{cnt}}_0,o^{\mathrm{cnt}}_1,o^{\mathrm{cnt}}_2)$, inference computes mention log-odds $u_v=\log(\exp o_{v,+}+\exp o_{v,-})-o_{v,0}$, predicted count $m=\arg\max_{c\in\{0,1,2\}} o^{\mathrm{cnt}}_c$, active signs $s_v=\operatorname{sign}(o_{v,+}-o_{v,-})$, and single-condition polarity factor $d=\tanh((o_{v^*,+}-o_{v^*,-})/2)$. Each training statement packs $W=7$ attribute hypotheses (retaining all $0\le|\mathcal{A}|\le 2$ active attributes) plus the count pair. On MIND, two unmentioned slots come from top-4 same-facet TF-IDF nearest neighbors ($\text{min\_df}=3$) of build-time single requests; Beauty and ML-25M sample uniformly.

For a minibatch with 3-way logits $o_{n,j}$, fourth auxiliary intensity scalar $o_{n,j}^{\mathrm{aux}}$, class target $y_{n,j}\in\{0,1,2\}$, ordinal tier $\gamma_{n,j}\in\{-1,0,1,2\}$, and 3-way cross-entropy (CE) $\operatorname{CE}_{n,j}$, training minimizes
\begin{equation}
\begin{aligned}
\mathcal{L}_{\mathrm{read}}
&= \mathcal{L}_{\mathrm{det}}+\mathcal{L}_{\mathrm{cnt}}+\mathcal{L}_{\mathrm{ord}} \\
&\quad +0.3\,\mathcal{L}_{\mathrm{across}}+0.3\,\mathcal{L}_{\mathrm{within}},
\end{aligned}
\label{eq:app-reader-loss}
\end{equation}
where, with $N_{\neq 0}=\max(1,\sum_{n,j}\mathbb{I}[y_{n,j}\neq 0])$ and $N_0=\max(1,\sum_{n,j}\mathbb{I}[y_{n,j}=0])$, $\mathcal{L}_{\mathrm{det}}$ balances active and inactive pairs equally:
\begin{equation}
\begin{aligned}
\mathcal{L}_{\mathrm{det}}
&= \frac{1}{N_{\neq 0}}\sum_{n,j}\mathbb{I}[y_{n,j}\neq 0]\,\operatorname{CE}_{n,j} \\
&\quad +\frac{1}{N_0}\sum_{n,j}\mathbb{I}[y_{n,j}=0]\,\operatorname{CE}_{n,j}.
\end{aligned}
\label{eq:app-detect-loss}
\end{equation}
$\mathcal{L}_{\mathrm{cnt}}$ is 3-way CE on $o^{\mathrm{cnt}}_n$ against true count $m_n\in\{0,1,2\}$. Letting $N_\gamma=\max(1,\sum_{n,j}\mathbb{I}[\gamma_{n,j}\ge 0])$, $\mathcal{L}_{\mathrm{ord}}$ applies two-threshold cumulative binary cross-entropy (BCE) at $\pm 2$:
\begin{equation}
\begin{aligned}
\mathcal{L}_{\mathrm{ord}}
&= \frac{1}{2 N_{\gamma}}\sum_{n,j:\,\gamma_{n,j}\ge 0}\Big[ \\
&\quad \operatorname{BCE}\!\big(o_{n,j}^{\mathrm{aux}}+2,\,\mathbb{I}[\gamma_{n,j}\ge 1]\big) \\
&\quad +\operatorname{BCE}\!\big(o_{n,j}^{\mathrm{aux}}-2,\,\mathbb{I}[\gamma_{n,j}\ge 2]\big)\Big],
\end{aligned}
\label{eq:app-ordinal-loss}
\end{equation}
while $\mathcal{L}_{\mathrm{across}}$ and $\mathcal{L}_{\mathrm{within}}$ apply margin-1 hinge ranking to $o^{\mathrm{aux}}$ across bundle intensity ladders and within priority pairs. Full inference never uses $o^{\mathrm{aux}}$. Checkpoints and count policy (count head vs.\ absolute threshold $\theta\in\{-1,\dots,7\}$) maximize the weighted build-label development accuracy ($0.65$ single + $0.15$ dual + $0.10$ intensity ladder + $0.05$ priority + $0.05$ neutral); all nine main checkpoints selected the count head.

\subsection{History Formula, Collisions, Normalization, and Adapters}
\label{app:adapters}

\paragraph{Co-visitation history support.}
Given binary training user--item matrix $X$, co-visitation matrix $C=X^\top X$, and up to $m_H\le 10$ newest-first visible items $(H_0,\dots,H_{m_H-1})$, candidate $i$'s support is
\begin{equation}
\begin{aligned}
&h_i(H)= \\
&\;\log\!\left(1+1000\sum_{j=0}^{m_H-1}\rho_j\frac{C_{H_j,i}}{C_{H_j,H_j}+5}\right), \\
&\rho_j=\frac{0.85^j}{\sum_{t=0}^{m_H-1} 0.85^t}.
\end{aligned}
\label{eq:app-history}
\end{equation}

\paragraph{Terminal SID collisions.}
When items $\mathcal{I}(q_L)$ share fixed-length SID $q_L$, the Executor averages their build attributes $\bar{a}_{q_L}=|\mathcal{I}(q_L)|^{-1}\sum_{i\in\mathcal{I}(q_L)} a_i$ and sets
\begin{equation}
\begin{aligned}
&g_x(q_L\mid H)= \\
&\;\sum_{v=1}^{K}\log\!\left(1-\bar{a}_{q_L,v}+\bar{a}_{q_L,v}e^{w_{x,v}}\right),
\end{aligned}
\label{eq:app-collision}
\end{equation}
with no $\eta h_i$ term at the leaf (reducing to $a_i^\top w_x=b_i$ on unique leaves; representative item follows the host's first-item mapping).

\paragraph{Unnormalized step scores.}
\begin{proposition}[Path-dependent distortion under renormalization]
\label{prop:unnormalized}
Let $\mathcal{K}(q_{\ell-1})$ be legal extensions of $q_{\ell-1}$ and $\ell_\theta(z_\ell\mid q_{\ell-1})=\log P_\theta(z_\ell\mid H,q_{\ell-1})$. Step-wise log-softmax renormalization shifts completed scores by a path-dependent penalty:
\begin{equation}
\begin{aligned}
S_x^{\mathrm{norm}}(i\mid H)
&= S_x^{\mathrm{unnorm}}(i\mid H)-\sum_{\ell=1}^{L} r_x(q_{\ell-1}), \\
r_x(q_{\ell-1})
&= \log\sum_{k\in\mathcal{K}(q_{\ell-1})} \\
&\quad \exp\!\big(\ell_\theta(k\mid q_{\ell-1})+g_x(q_{\ell-1}k\mid H)\big).
\end{aligned}
\label{eq:app-renorm}
\end{equation}
\end{proposition}
\begin{proof}
Renormalizing step $\ell$ subtracts $r_x(q_{\ell-1})$ from each extension; summing over $\ell=1,\dots,L$ gives Eq.~\eqref{eq:app-renorm}. Distinct paths traverse different prefixes and therefore incur unequal penalties, distorting rankings.
\end{proof}

\paragraph{Host adapters and exact complexity.}
Fixed-length hosts (MiniOneRec, TIGER, LC-Rec, OneRec-1.7B) align per-level prefix keys to lookup tables; unconstrained ETEGRec assigns zero bias off-trie; variable-length OpenP5 appends EOS to item paths and applies native length normalization prior to $+\alpha h_i(H)$. Offline trie construction takes $O(|\mathcal{I}|L\log|\mathcal{I}|)$ time once per catalog. Online per unique request: (1)~$K+1$ batched BART-large passes; (2)~catalog preparation in $O(|\mathcal{I}|(K+L)+\sum_{j}\operatorname{nnz}(C_{H_j,:}))$ vectorized operations; and (3)~$O(B|\mathcal{V}_\ell|)$ per-step lookups plus $O(Bm_H+B\log B)$ terminal reranking.

\section{Request-Reading Diagnostics}
\label{app:reading-diagnostics}

\begin{table*}[t]
  \caption{\textbf{Full MIND topic-only negation diagnostics} (4,719 POS, 4,329 NEG = 1,259 across 6 held-out idioms + 3,070 across 14 standard templates; ignoring requests gives 0.190 Viol). $\pm$ denotes 3-seed population standard deviation; $^\dagger$seed 2028. Bold and underline mark best and second-best unrounded means (tied first-place cells are all bolded).}
  \label{tab:reading}
  \centering
  \footnotesize
  \setlength{\tabcolsep}{3.5pt}
  \begin{tabular}{llcrrrr}
    \toprule
    Method & Request Reader & Updated & Viol (6 idioms)$\downarrow$ & Viol (14 std.)$\downarrow$ & Pol.\ acc.\ (6 idioms)$\uparrow$ & Pol.\ acc.\ (14 std.)$\uparrow$ \\
    \midrule
    Prompt fine-tuning & Backbone & Yes & 0.5702 $\pm$ 0.0751 & 0.0257 $\pm$ 0.0041 & -- & -- \\
    Attr.-embedding control$^\dagger$ & Backbone & Yes & 0.6438 $\pm$ 0.0226 & 0.0082 $\pm$ 0.0022 & 0.3670 & \textbf{1.0000} \\
    Attr.-embedding (split)$^\dagger$ & Backbone & Yes & 0.6045 & 0.0261 & 0.3948 & 0.9997 \\
    CRAMER & Separate RoBERTa & No & \underline{0.0545 $\pm$ 0.0188} & 0.0385 $\pm$ 0.0117 & -- & -- \\
    Zero-shot NLI + Full & Frozen BART-MNLI & No & 0.1175 & 0.0217 & \underline{0.8578} & 0.9557 \\
    RoBERTa Reader + Full & Fine-tuned RoBERTa & No & 0.2762 $\pm$ 0.0442 & \textbf{0.0000 $\pm$ 0.0000} & 0.7239 $\pm$ 0.0442 & \textbf{1.0000 $\pm$ 0.0000} \\
    ReqSteer (BART-MNLI + Full) & Fine-tuned BART-MNLI & No & \textbf{0.0487 $\pm$ 0.0505} & \textbf{0.0000 $\pm$ 0.0000} & \textbf{0.9510 $\pm$ 0.0504} & \textbf{1.0000 $\pm$ 0.0000} \\
    \bottomrule
  \end{tabular}

  \par\medskip
  \caption{\textbf{Linear polarity probe on pre-first-SID backbone hidden states} (6,000 examples, 5-fold cross-validation (CV); tuned rows use seed 2028). Bold and underline mark best and second-best means per column.}
  \label{tab:probe}
  \centering
  \footnotesize
  \setlength{\tabcolsep}{5pt}
  \begin{tabular}{lrrrr}
    \toprule
    Hidden state from & Train (5-fold CV)$\uparrow$ & Test POS$\uparrow$ & Test NEG (14 std.)$\uparrow$ & Test NEG (6 idioms)$\uparrow$ \\
    \midrule
    Frozen backbone (never trained on requests) & 0.8482 & 0.7290 & 0.9147 & \textbf{0.6759} \\
    Attribute-embedding control & \textbf{1.0000} & \underline{0.9589} & \textbf{1.0000} & \underline{0.3995} \\
    Attribute-embedding control, split & \textbf{1.0000} & \textbf{0.9996} & \underline{0.9997} & 0.3860 \\
    \bottomrule
  \end{tabular}
\end{table*}

The isolated MIND topic-only diagnostic uses MiniOneRec seed 2026 and evaluates six informal negation idioms lacking explicit markers (``no''/``not'') alongside 14 standard negative templates (Tables~\ref{tab:reading}--\ref{tab:probe}). Splitting polarity and topic heads does not prevent backbone-tuning collapse on held-out idioms, whereas decoupled readers avoid the 57.0\%--64.4\% violation jump.

\section{Additional Sensitivity and Model-Size Results}
\label{app:additional-experiments}
\label{app:reader-settings}
\label{app:backbone-size}

\begin{figure*}[t]
  \centering
  \includegraphics[width=0.72\textwidth]{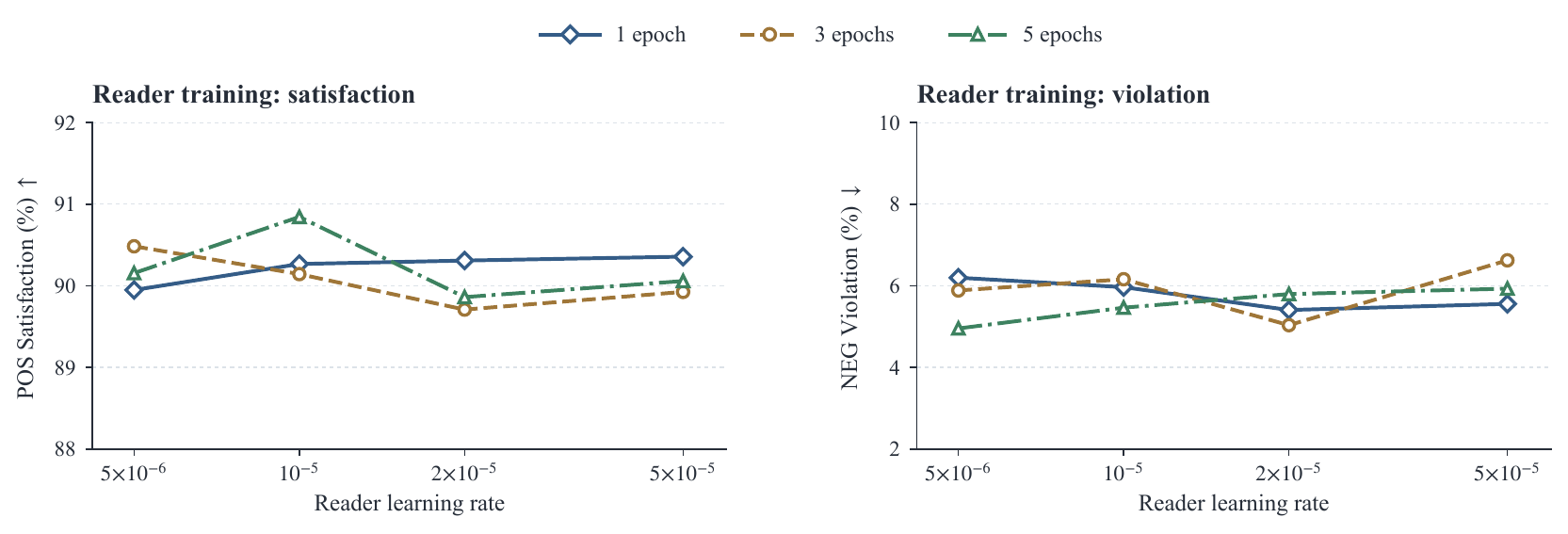}
  \caption{\textbf{Reader-training sensitivity on MIND (B-eval).} Left and right panels show POS satisfaction and NEG violation across base learning rates for one, three, and five epochs.}
  \label{fig:reader-sensitivity}

  \par\medskip
  \noindent
  \begin{minipage}[t]{0.48\textwidth}
    \vspace{0pt}
    \centering
    \includegraphics[width=0.92\linewidth]{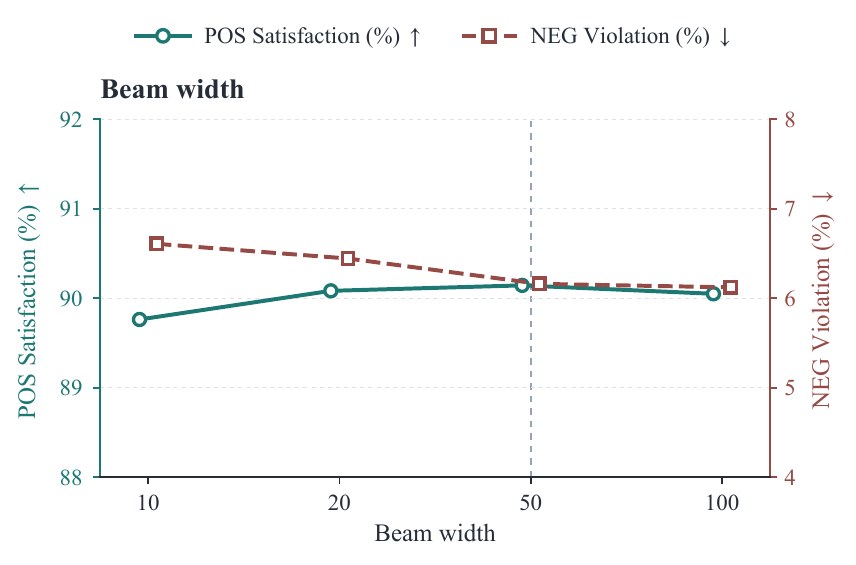}
    \caption{\textbf{Beam-width sensitivity on MIND (B-eval).} Solid teal circles show POS satisfaction; dashed rose squares show NEG violation at $\lambda_+/\lambda_-=32/8$.}
    \label{fig:beam-sensitivity}
  \end{minipage}\hfill
  \begin{minipage}[t]{0.48\textwidth}
    \vspace{0pt}
    \centering
    \includegraphics[width=0.96\linewidth]{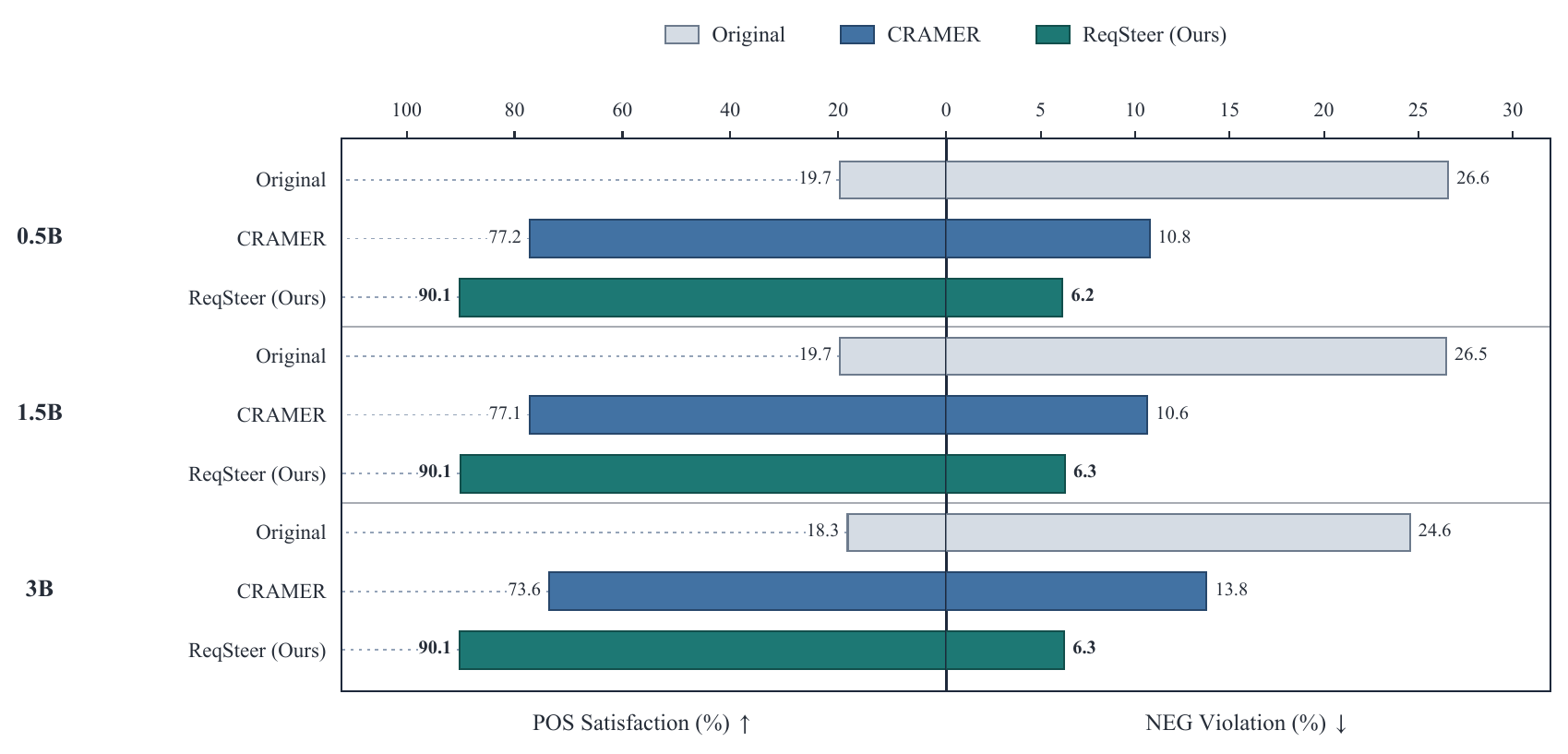}
    \caption{\textbf{Controller reuse on 0.5B, 1.5B, and 3B MiniOneRec hosts.} ReqSteer reuses three frozen MIND Readers; CRAMER trains a seed-2026 controller per scale.}
    \label{fig:backbone-size}
  \end{minipage}
\end{figure*}

Figures~\ref{fig:reader-sensitivity}--\ref{fig:backbone-size} report Reader-training, beam-width, and backbone-scale sweeps on MIND under cross-annotation evaluation B (frozen MiniOneRec seed 2026 and three MIND Readers; CRAMER uses seed 2026 per scale).

\paragraph{Beam width.}
At $B=10$, top-10 slot fill drops to 97.9\% (POS) and 93.2\% (NEG), lowering POS NDCG@10 to 0.1208. Across $B\in\{20,50,100\}$, all ten slots fill completely, POS satisfaction holds near 90.1\%, and NEG violation stays between 6.1\% and 6.4\%.

\paragraph{Reader training.}
Across all 12 learning-rate and epoch combinations ($5\times 10^{-6}$ to $5\times 10^{-5}$, 1--5 epochs), POS satisfaction remains within 89.7\%--90.8\% and NEG violation within 5.0\%--6.6\%, with the default 3-epoch $10^{-5}$ budget maximizing build-label development score (0.9722 vs.\ 0.9693 at 5 epochs).

\paragraph{Backbone parameter sizes.}
Reusing the same three frozen MIND Readers across 0.5B, 1.5B, and 3B MiniOneRec hosts keeps POS satisfaction at 90.1\% and NEG violation at 6.2\%--6.3\%, while per-scale CRAMER drops from 77.2\% to 73.6\% satisfaction and rises from 10.8\% to 13.8\% violation at 3B (while retaining higher NEG NDCG@10 on 1.5B and 3B).

\section{Extended Benchmark Breakdowns}
\label{app:extended-results}

Tables~\ref{tab:app-label-shift}, \ref{tab:app-ml25m-cuts}, \ref{tab:app-ablation-other}, and~\ref{tab:app-reader-recog} provide the build-versus-evaluation label comparison, ML-25M separate 0.5/0.7 cutoffs, MIND and ML-25M executor ablations complementing Table~\ref{tab:ablation}, and Reader recognition accuracy across all 16 single and compositional groups.

\begin{table*}[t]
  \centering
  \caption{\textbf{Build-label versus cross-annotation / dual-threshold evaluation on fixed ReqSteer lists.} Identical Top-10 lists are scored under build labels (A / 0.6) versus primary evaluation labels (B / 0.5--0.7 average).}
  \label{tab:app-label-shift}
  \footnotesize
  \setlength{\tabcolsep}{3.5pt}
  \begin{tabular}{llrrrrrrrrrr}
    \toprule
    Dataset & Eval.\ Matrix & SEQ N & SEQ R & Sat$\uparrow$ & AllSat$\uparrow$ & POS N & POS R & Viol$\downarrow$ & Clean$\uparrow$ & NEG N & NEG R \\
    \midrule
    MIND & Build Label A & 0.0527 & 0.0986 & 0.973 & 0.953 & 0.1276 & 0.2188 & 0.031 & 0.947 & 0.0329 & 0.0500 \\
    MIND & Cross-Annot.\ B & 0.0527 & 0.0986 & 0.901 & 0.573 & 0.1276 & 0.2188 & 0.062 & 0.760 & 0.0329 & 0.0500 \\
    Beauty & Build Label A & 0.0054 & 0.0116 & 0.963 & 0.953 & 0.0348 & 0.0640 & 0.028 & 0.960 & 0.0119 & 0.0195 \\
    Beauty & Cross-Annot.\ B & 0.0054 & 0.0116 & 0.899 & 0.690 & 0.0348 & 0.0640 & 0.037 & 0.906 & 0.0119 & 0.0195 \\
    ML-25M & Build Cutoff 0.6 & 0.0730 & 0.1352 & 0.994 & 0.991 & 0.2617 & 0.4478 & 0.001 & 0.996 & 0.0633 & 0.1019 \\
    ML-25M & 0.5 \& 0.7 Avg & 0.0730 & 0.1352 & 0.959 & 0.795 & 0.2617 & 0.4478 & 0.003 & 0.980 & 0.0633 & 0.1019 \\
    \bottomrule
  \end{tabular}

  \par\medskip
  \caption{\textbf{ML-25M separate Tag Genome cutoffs (0.5 vs.\ 0.7).} Bold and underline mark best and second-best unrounded means per column.}
  \label{tab:app-ml25m-cuts}
  \footnotesize
  \setlength{\tabcolsep}{4.5pt}
  \begin{tabular}{lrrrrrrrr}
    \toprule
    & \multicolumn{4}{c}{Cutoff 0.5} & \multicolumn{4}{c}{Cutoff 0.7} \\
    \cmidrule(lr){2-5}\cmidrule(lr){6-9}
    Method & Sat$\uparrow$ & AllSat$\uparrow$ & Viol$\downarrow$ & Clean$\uparrow$ & Sat$\uparrow$ & AllSat$\uparrow$ & Viol$\downarrow$ & Clean$\uparrow$ \\
    \midrule
    ReqSteer (ours) & \textbf{0.995} & \textbf{0.991} & \textbf{0.004} & \textbf{0.965} & \textbf{0.923} & \textbf{0.599} & \textbf{0.001} & \textbf{0.996} \\
    CRAMER & 0.937 & 0.767 & 0.083 & 0.542 & 0.870 & 0.481 & 0.065 & 0.625 \\
    CTRL-Rec & 0.701 & 0.300 & \underline{0.009} & \underline{0.953} & 0.639 & 0.195 & 0.004 & 0.992 \\
    JAM & 0.612 & 0.107 & 0.330 & 0.150 & 0.562 & 0.078 & 0.299 & 0.173 \\
    DPR & 0.205 & 0.000 & 0.178 & 0.285 & 0.179 & 0.000 & 0.157 & 0.326 \\
    RecLM-gen & 0.867 & 0.716 & 0.135 & 0.446 & 0.793 & 0.420 & 0.115 & 0.506 \\
    MHP (shared Reader) & \underline{0.992} & \underline{0.986} & 0.014 & 0.896 & \underline{0.906} & \underline{0.551} & \underline{0.002} & \underline{0.993} \\
    \bottomrule
  \end{tabular}
\end{table*}

\begin{table*}[t]
  \centering
  \caption{\textbf{Executor ablations on MIND and ML-25M} (same 3-seed domain Readers; MIND SEQ N/R = 0.0527/0.0986; ML-25M SEQ N/R = 0.0730/0.1352). Bold and underline mark best and second-best unrounded means per dataset.}
  \label{tab:app-ablation-other}
  \footnotesize
  \setlength{\tabcolsep}{4pt}
  \begin{tabular}{llrrrrrrrr}
    \toprule
    Dataset & Executor Strategy & Sat$\uparrow$ & AllSat$\uparrow$ & POS N & POS R & Viol$\downarrow$ & Clean$\uparrow$ & NEG N & NEG R \\
    \midrule
    MIND & No Control & 0.197 & 0.006 & 0.0346 & 0.0655 & 0.266 & 0.289 & 0.0278 & 0.0428 \\
    MIND & Leaf-Only & 0.640 & 0.264 & 0.1010 & 0.1496 & 0.070 & 0.745 & \textbf{0.0330} & \underline{0.0499} \\
    MIND & Hard Mask & 0.896 & 0.565 & \textbf{0.1318} & \underline{0.2232} & 0.072 & 0.749 & 0.0329 & 0.0497 \\
    MIND & Potential Diff.\ ($\Delta V$) & 0.899 & 0.562 & \underline{0.1311} & 0.2216 & 0.067 & 0.750 & \underline{0.0330} & 0.0499 \\
    MIND & w/o Terminal History & \textbf{0.903} & \textbf{0.578} & 0.1308 & \textbf{0.2267} & \textbf{0.059} & \underline{0.756} & 0.0316 & 0.0479 \\
    MIND & Full (ReqSteer) & \underline{0.901} & \underline{0.573} & 0.1276 & 0.2188 & \underline{0.062} & \textbf{0.760} & 0.0329 & \textbf{0.0500} \\
    \midrule
    ML-25M & No Control & 0.153 & 0.000 & 0.0613 & 0.1177 & 0.183 & 0.324 & 0.0491 & 0.0809 \\
    ML-25M & Leaf-Only & 0.594 & 0.275 & 0.1910 & 0.2771 & 0.006 & 0.958 & \underline{0.0648} & \textbf{0.1030} \\
    ML-25M & Hard Mask & 0.953 & 0.781 & 0.2601 & 0.4384 & 0.009 & 0.937 & \textbf{0.0654} & \underline{0.1028} \\
    ML-25M & Potential Diff.\ ($\Delta V$) & 0.955 & 0.784 & \underline{0.2615} & \underline{0.4437} & 0.006 & 0.960 & 0.0645 & 0.1023 \\
    ML-25M & w/o Terminal History & \underline{0.956} & \underline{0.786} & 0.2531 & 0.4314 & \textbf{0.002} & \textbf{0.985} & 0.0571 & 0.0935 \\
    ML-25M & Full (ReqSteer) & \textbf{0.959} & \textbf{0.795} & \textbf{0.2617} & \textbf{0.4478} & \underline{0.003} & \underline{0.980} & 0.0633 & 0.1019 \\
    \bottomrule
  \end{tabular}

  \par\medskip
  \caption{\textbf{Reader intent recognition accuracy versus downstream compliance across all 16 request groups.} Exact Match checks the full signed attribute set; Signed F1 evaluates signed (attribute, polarity) pairs; Count Acc.\ checks predicted cardinality $m$; Slot Comp.\ reports Sat, $1-\text{Viol}$, or Joint; Full-Page reports AllSat, Clean, or FullPage.}
  \label{tab:app-reader-recog}
  \footnotesize
  \setlength{\tabcolsep}{4pt}
  \begin{tabular}{llrrrrrr}
    \toprule
    Dataset & Request Group & $n$ & Exact Match & Signed F1 & Count Acc. & Slot Comp. & Full-Page \\
    \midrule
    MIND & Single POS / Single NEG & 4,974 / 4,174 & 0.953 / 0.875 & 0.954 / 0.875 & 0.998 / 1.000 & 0.901 / 0.938 & 0.573 / 0.760 \\
    MIND & Standard PP / Standard PN & 4,645 / 4,980 & 0.909 / 0.981 & 0.969 / 0.994 & 0.916 / 0.981 & 0.815 / 0.892 & 0.250 / 0.489 \\
    MIND & Held-Out Short PP / PN & 681 / 786 & 0.952 / 0.996 & 0.977 / 0.999 & 0.996 / 0.996 & 0.821 / 0.877 & 0.179 / 0.425 \\
    MIND & Indirect Paraphrase PP / PN & 1,915 / 1,671 & 0.072 / 0.202 & 0.683 / 0.689 & 0.072 / 0.228 & 0.451 / 0.449 & 0.065 / 0.141 \\
    Beauty & Single POS / Single NEG & 4,319 / 274 & 0.961 / 0.922 & 0.961 / 0.922 & 1.000 / 1.000 & 0.899 / 0.963 & 0.690 / 0.906 \\
    Beauty & Indirect Paraphrase PP / PN & 596 / 4,221 & 0.046 / 0.176 & 0.661 / 0.634 & 0.049 / 0.252 & 0.415 / 0.504 & 0.105 / 0.313 \\
    ML-25M & Single POS / Single NEG & 4,913 / 4,057 & 0.986 / 0.991 & 0.986 / 0.991 & 1.000 / 1.000 & 0.959 / 0.997 & 0.795 / 0.980 \\
    ML-25M & Indirect Paraphrase PP / PN & 785 / 4,608 & 0.557 / 0.526 & 0.847 / 0.805 & 0.575 / 0.564 & 0.698 / 0.621 & 0.373 / 0.413 \\
    \bottomrule
  \end{tabular}
\end{table*}

\end{document}